\documentclass{iopjournal}
\usepackage{ragged2e}
\AtBeginDocument{\justifying}
\usepackage{subcaption}
\usepackage{cite}
\begin{document}

\articletype{Paper}

\title{Optimization of Non-stellarator-symmetric Omnigenous Magnetic Fields}

\author{Junhao Liu$^1$, Guodong Yu$^1$, Hengqian Liu$^1$ and Caoxiang Zhu$^{1,*}$}

\affil{$^1$CAS Key Laboratory of Frontier Physics in Controlled Nuclear Fusion, School of Nuclear Science and Technology, University of Science and Technology of China, Hefei, Anhui 230026, China}

\email{caoxiangzhu@ustc.edu.cn}


\begin{abstract}
Modern stellarator optimization typically imposes stellarator symmetry to reduce the number of degrees of freedom required to describe the three-dimensional plasma boundary. However, stellarator symmetry is not a necessary condition for omnigenity, which ensures vanishing bounce-averaged radial drifts of trapped particles. Here, we extend omnigenity optimization to non-stellarator-symmetric equilibria. By exploiting the homeomorphic mapping between asymmetric magnetic fields in Boozer coordinates and stellarator-symmetric representations in prescribed auxiliary coordinates, we construct non-stellarator-symmetric quasi-axisymmetric, quasi-helical, and quasi-isodynamic configurations. 
Direct optimization for quasi-axisymmetry without a prescribed target magnetic field consistently yields nearly stellarator-symmetric configurations, starting from either a boundary with a circular cross-section or randomly perturbed asymmetric boundaries.
These results suggest an intrinsic tendency toward stellarator symmetry in quasi-axisymmetric optimization, even when this symmetry is not explicitly imposed.
\end{abstract}

\section{Introduction}
\label{sec: Introduction}
Stellarators primarily use three-dimensional (3D) magnetic fields generated by external coils to confine fusion plasmas, enabling steady-state operation without relying on a large transformer to drive the plasma current \cite{spitzer1958stellarator, helander2014theory}. This 3D configuration provides substantial freedom for magnetic-field design and expands the design space for equilibrium boundaries and coils. To reduce the number of optimization variables and engineering complexity, stellarator optimization commonly imposes stellarator symmetry \textit{a priori}. Stellarator symmetry means that the configuration is invariant when both the poloidal and toroidal angles on a flux surface are reversed; in cylindrical coordinates with the symmetry plane chosen as $\phi=0$, this operation is represented by $(R,\phi,Z) \rightarrow (R,-\phi,-Z)$ \cite{dewar1998stellarator}. This constraint has two main advantages. First, in commonly used boundary parameterizations, retaining only the stellarator-symmetric components and removing the asymmetric components can reduce the number of shape degrees of freedom by approximately one half, thereby reducing the dimension of the optimization problem. Second, for modular-coil systems constructed by symmetry replication, stellarator symmetry can halve the number of independently designed coil shapes for a fixed number of field periods and total coils, reducing the number of coil types that must be designed and manufactured separately. Stellarator symmetry has therefore been a common constraint in configuration optimization. It is nevertheless only a restriction of the design space: it is not required for a 3D magnetohydrodynamic (MHD) equilibrium, nor is it necessary for quasisymmetry (QS) or omnigenity \cite{landreman2019direct, dudt2024magnetic}.

Omnigenity requires the bounce-averaged radial drift of trapped particles to vanish and is an important optimization criterion for improving neoclassical transport and particle confinement in stellarators \cite{hall1975three, cary1997omnigenity}. Cary and Shasharina established the fundamental constraints on omnigenous magnetic-field-strength ( $B=|\mathbf{B}|$ ) distributions \cite{cary1997omnigenity}. Landreman and Catto generalized these constraints to different closure topologies of constant-$B$ contours and developed the corresponding transport theory \cite{landreman2012omnigenity}. Parra \textit{et al.} further constructed omnigenous magnetic fields with different local extrema, thereby expanding the range of allowed particle-trapping wells along magnetic field lines \cite{parra2015less}. For configuration construction and numerical optimization, Plunk \textit{et al.} developed a near-axis construction method for omnigenity \cite{plunk2019direct}; Landreman and Paul obtained high-precision quasi-axisymmetric (QA) and quasi-helical (QH) equilibria \cite{landreman2022magnetic}; Goodman \textit{et al.} developed an optimization method for quasi-isodynamic (QI) magnetic fields \cite{goodman2023constructing}; and Dudt \textit{et al.} used DESC \cite{dudt2020desc} to optimize general omnigenous equilibria with different closure topologies \cite{dudt2024magnetic}. The OOPS method developed by Liu \& Yu \textit{et al.} uses a homeomorphic mapping of constant-$B$ contours to formulate the optimization of different classes of omnigenous fields as the minimization of asymmetric components in transformed coordinates, and was subsequently applied to combined omnigenity and piecewise-omnigenity optimization \cite{liu2025optimizing, liu2026optimization}. These representative numerical optimizations have mainly used stellarator-symmetric boundaries. To our knowledge, no previous work has systematically optimized QA, QH, and QI configurations for omnigenity after removing this boundary constraint.

Existing studies of non-stellarator-symmetric fields have addressed transport calculations, near-axis configuration construction, and exact analytical equilibria. Nemov \textit{et al.} developed a method for calculating the magnetic-surface-function gradient in non-stellarator-symmetric fields and evaluated the effective ripple and bootstrap-current geometric factors associated with asymmetric magnetic fields in an actual device \cite{nemov2010calculation}. That work assessed the transport properties of a practical asymmetric field but did not optimize omnigenity. Landreman, Sengupta, and Plunk constructed non-stellarator-symmetric QA configurations using an asymmetric magnetic axis and nonzero near-axis shape parameters, and used VMEC \cite{hirshman1983steepest} and the Boozer spectrum \cite{boozer1981plasma} to verify the scaling of the QS error with aspect ratio \cite{landreman2019direct}. Their construction satisfies first-order near-axis QS but does not perform finite-aspect-ratio boundary optimization. Recently, Issan \textit{et al.} constructed two families of exact non-stellarator-symmetric ideal-MHD equilibria with nested toroidal flux surfaces, non-constant pressure, and finite rotational transform \cite{issan2026analyticnonaxisymmetric3dmhd}. These analytical solutions provide benchmarks for three-dimensional equilibrium solvers, but do not address optimization for omnigenity. The general omnigenity parameterization of Dudt \textit{et al.} permits non-stellarator-symmetric target fields, but the reported equilibrium-optimization examples retain stellarator symmetry \cite{dudt2024magnetic}.

In this work, we optimize non-stellarator-symmetric configurations using the SIMSOPT framework \cite{landreman2021simsopt} and VMEC fixed-boundary equilibria.
We extend OOPS to the case in which the equilibrium boundary contains both stellarator-symmetric and asymmetric components. The extension exploits the fact that a non-stellarator-symmetric magnetic field in Boozer space remains homeomorphically related to a stellarator-symmetric target field in $(\alpha,\eta)$ space. By modifying the mapping, removing stellarator symmetry from the equilibrium boundary, and including the complete magnetic-field spectrum in the OOPS residual, we continue to minimize asymmetric magnetic-field components in $(\alpha,\eta)$ space. We further define a real-space geometric metric $\gamma_{\mathrm{geo}}$ that quantifies boundary asymmetry after removing the effects of global toroidal rotation and poloidal-angle parameterization. Using this method, we obtain non-stellarator-symmetric QA, QH, and QI equilibria.
We have compared their magnetic-field symmetry accuracy, neoclassical transport, and fast-particle confinement, and examined the evolution of geometric asymmetry during direct QA optimization.

The remainder of this paper is organized as follows. Section \ref{sec: Optimization method} introduces the OOPS method, its extension to non-stellarator-symmetric fields, the SIMSOPT and VMEC optimization setup, and the geometric asymmetry metric $\gamma_{\mathrm{geo}}$ used in post-processing. Section \ref{sec: Results of non-stellarator-symmetric optimization} presents the optimization results and confinement properties of non-stellarator-symmetric QA, QH, and QI configurations. Section \ref{sec: Geometric symmetry tendency in direct QA optimization} reports the tendency toward the stellarator-symmetric region during direct QA optimization. Section \ref{sec: Conclusion and discussion} summarizes the main results and discusses limitations and future directions.

\section{Optimization method}
\label{sec: Optimization method}

\subsection{The OOPS method}
\label{subsec: OOPS method}
The OOPS method proposed by Liu \& Yu \textit{et al.} \cite{liu2025optimizing} uses a modified Cary-Shasharina coordinate transformation to express omnigenity residuals for different closure topologies of constant-$B$ contours as the asymmetric component of the magnetic field in transformed coordinates. It can therefore be used to optimize QA, QH, and QI fields without directly calculating the second adiabatic invariant or matching pointwise $B$ field. At each objective-function evaluation, the VMEC equilibrium is first transformed to Boozer coordinates, after which a continuous invertible mapping is constructed between the coordinates $(\alpha,\eta)$ and the Boozer coordinates $(\theta_B,\zeta_B)$ . Here, $\alpha \in [0,2\pi]$ labels magnetic field lines, $\eta \in [-\pi,\pi]$ labels constant-$B$ contours, and $\eta=0$ and $\eta=\pm\pi$ correspond to $B_\mathrm{min}$ and $B_\mathrm{max}$, respectively, within a single magnetic well. In $(\alpha,\eta)$ space, a magnetic field satisfying the target omnigenity depends only on $\eta$ and is even in $\eta=0$ .

The mapping function in OOPS is written as
\begin{equation}
S(\alpha ,\eta )={\sum}_{m}{s}_{m}\sin[my(\alpha ,\eta )],\qquad \qquad D(\eta )=\pi -|\eta |+{\sum}_{n}{d}_{n}\cos\left[\left(n+\frac{1}{2}\right)\eta \right].
\end{equation}
We introduce the intermediate coordinates $(\widetilde{\theta},\widetilde{\zeta})$ through
\begin{equation}
\widetilde{\theta }=\alpha ,\qquad \qquad \widetilde{\zeta }=\eta -D(\eta )S(\alpha ,\eta ).
\end{equation}
\begin{equation}
y(\alpha ,\eta )=Y[\alpha \,\eta {]}^{\mathrm{T}},\qquad \qquad [{\theta }_{B}\,{\zeta }_{B}{]}^{\mathrm{T}}=M[\widetilde{\theta }\,\widetilde{\zeta }{]}^{\mathrm{T}}.
\end{equation}
The matrix $M$ and row vector $Y$ are determined by the toroidal, poloidal, or helical closure topology of the target contours. $S(\alpha,\eta)$ controls the shape of the constant-$B$ contours, and $D(\eta)$ determines the bounce distance between a pair of equal-$B$ points along a magnetic field line. For a stellarator-symmetric target field, $S$ is an odd function of $y$, whereas $D$ is an even function of $\eta$. After this mapping, OOPS only needs to minimize the component of $B(\alpha,\eta)$ that depends on $\alpha$, allowing the same form of the omnigenity objective to be used for different topologies.

\subsection{Extension to non-stellarator-symmetric fields}
\label{subsec: Extension to non-stellarator-symmetric fields}
A non-stellarator-symmetric magnetic-field distribution in Boozer space remains homeomorphically related to a stellarator-symmetric target distribution in $(\alpha,\eta)$ space. Therefore, extending OOPS does not require changing the definition of the target field in $(\alpha,\eta)$ space. Instead, the mapping between the two spaces must be modified by removing the odd-function restriction on $S(\alpha,\eta)$ and adding cosine terms to the original sine expansion:
\begin{equation}
S(\alpha ,\eta )={\sum}_{m}\left\{{s}_{m}^{(\mathrm{s})}\sin[my(\alpha ,\eta )]+{s}_{m}^{(\mathrm{c})}\cos[my(\alpha ,\eta )]\right\}.
\label{eq:general relation}
\end{equation}
Here, $s_m^{(\mathrm{s})}$ and $s_m^{(\mathrm{c})}$ are the sine and cosine mapping coefficients, respectively.

\begin{figure}[htbp]
\centering
\begin{subfigure}[b]{0.45\textwidth}
    \centering
    \includegraphics[width=\textwidth]{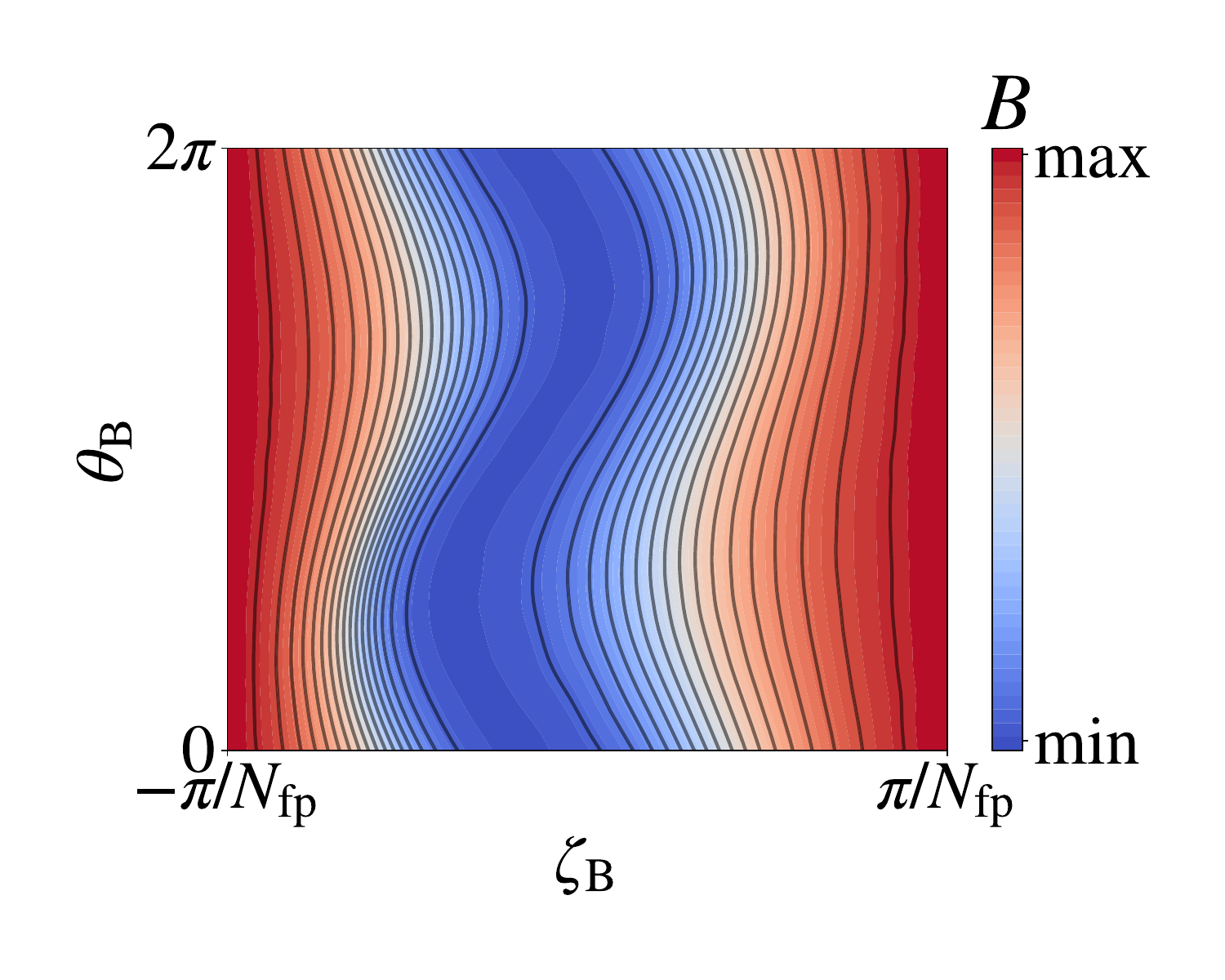}
    \caption{Boozer coordinates}
    \label{fig:QI_mapping_boozer}
\end{subfigure}
\hfill
\begin{subfigure}[b]{0.45\textwidth}
    \centering
    \includegraphics[width=\textwidth]{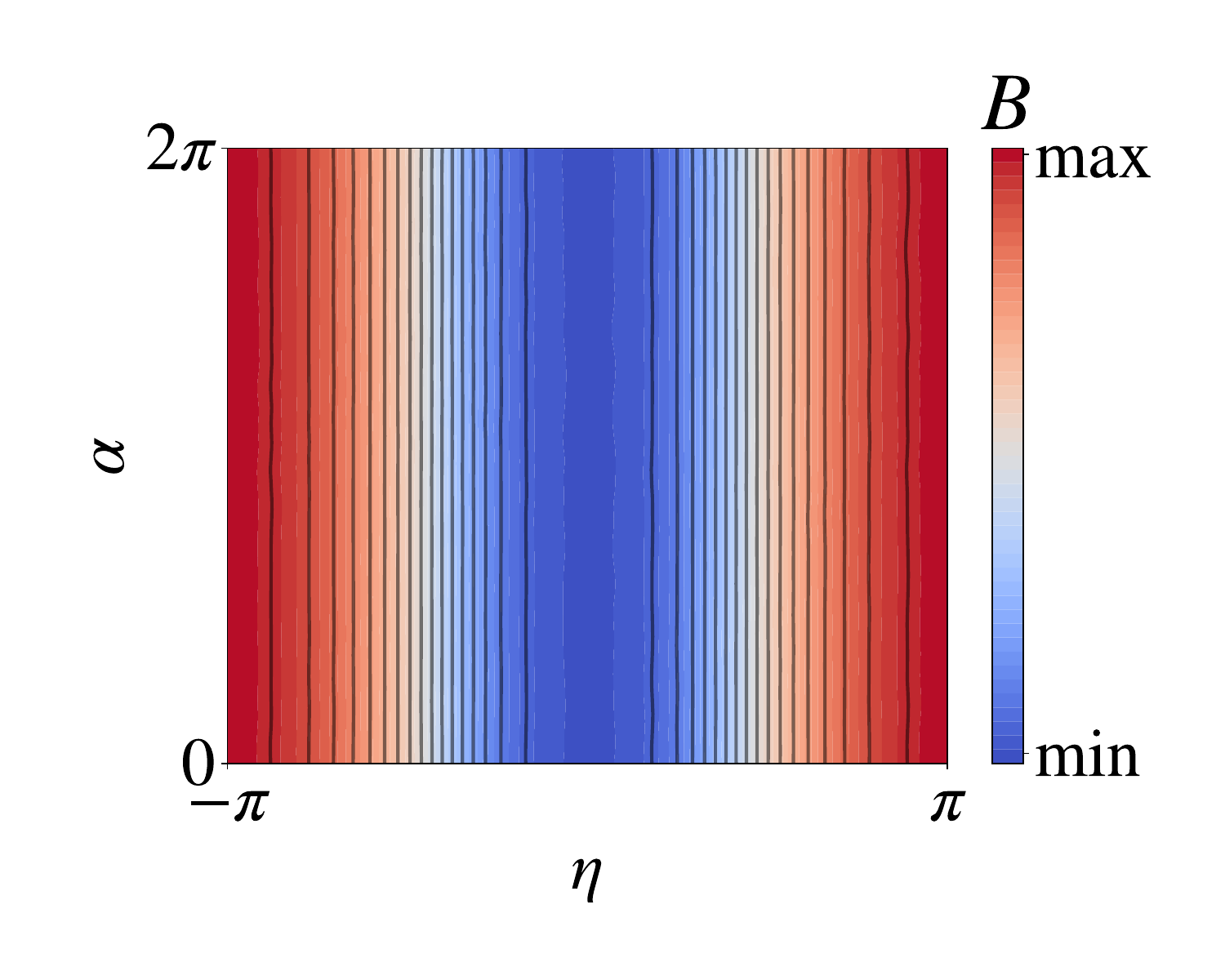}
    \caption{$(\alpha,\eta)$ coordinates}
    \label{fig:QI_mapping_eta_alpha}
\end{subfigure}
\caption{Constant-$B$ contours in different coordinates for non-stellarator-symmetric QI}
\label{fig:qi mapping}
\end{figure}

In this work, we use the simplest relation within this extension,
\begin{equation}
S(\alpha ,\eta )=A\sin[y(\alpha ,\eta )]+C,\qquad \qquad D(\eta )=\pi -|\eta |.
\label{eq:simplest relation}
\end{equation}
The constant term $C$ displaces the target magnetic field from the stellarator-symmetry relation imposed by the original mapping. Other nonzero cosine terms can likewise modify the mapping of constant-$B$ contours but are outside the scope of this work. We take $A=0$ for QA/QH and $A=0.2$ for QI; the stellarator-symmetric reference configurations use $C=0$, whereas the non-stellarator-symmetric configurations use $C=0.2$. The $A$ in equation \ref{eq:simplest relation} denotes the mapping amplitude, while the $A$ in equation \ref{eq:objective residual} denotes the aspect ratio; the two are distinguished by context. Figure \ref{fig:qi mapping} illustrates the effect of the mapping for a non-stellarator-symmetric QI example, showing the constant-$B$ contours in Boozer coordinates and in $(\alpha,\eta)$ coordinates. Whether or not the constant-$B$ contours exhibit stellarator symmetry in Boozer coordinates, the corresponding mapping must yield $B(\alpha,\eta)=B(\eta)=B(-\eta)$ in $(\alpha,\eta)$ coordinates for the omnigenous fields considered here. This independence of $\alpha$ and symmetry about $\eta=0$ ensure that the equal bounce distances is satisfied.

A non-stellarator-symmetric equilibrium also requires the sine components to be retained in the magnetic-field spectrum and in the OOPS residual. The complete Boozer spectrum is
\begin{equation}
B({\theta }_{B},{\zeta }_{B})={\sum}_{m,n}\left[{B}_{mn}^{\mathrm{c}}\cos(m{\theta }_{B}-n{N}_{\mathrm{fp}}{\zeta }_{B})+{B}_{mn}^{\mathrm{s}}\sin(m{\theta }_{B}-n{N}_{\mathrm{fp}}{\zeta }_{B})\right].
\label{eq:Boozer_B}
\end{equation}
After mapping to the $(\alpha,\eta)$ space, the new spectral coefficients, ${\tilde{B}}_{pq}^{\mathrm{c}}$ and ${\tilde{B}}_{pq}^{\mathrm{s}}$, will be 
\begin{equation}
B(\alpha ,\eta )={\sum}_{p,q}\left[{\tilde{B}}_{pq}^{\mathrm{c}}\cos(p\alpha -q\eta )+{\tilde{B}}_{pq}^{\mathrm{s}}\sin(p\alpha -q\eta )\right].
\end{equation}

For a stellarator-symmetric configuration, the OOPS objective remains
\begin{equation}
{f}_{\mathrm{omni}}={\sum}_{p\neq 0,q}{\left(\frac{{\tilde{B}}_{pq}^{\mathrm{c}}}{{\tilde{B}}_{00}^{\mathrm{c}}}\right)}^{2}.
\label{eq:omnigenity residual(stellarator-symmetric)}
\end{equation}
For a non-stellarator-symmetric configuration, the objective becomes
\begin{equation}
{f}_{\mathrm{omni}}={{\sum}_{p\neq 0,q}{\left(\frac{{\tilde{B}}_{pq}^{\mathrm{c}}}{{\tilde{B}}_{00}^{\mathrm{c}}}\right)}^{2}+{\sum}_{p,q}{\left(\frac{{\tilde{B}}_{pq}^{\mathrm{s}}}{{\tilde{B}}_{00}^{\mathrm{c}}}\right)}^{2}}.
\label{eq:omnigenity residual}
\end{equation}
The second term in equation \ref{eq:omnigenity residual} must include the sine components of $p=0$, because the target $B=B(\eta)$ must also be even in $\eta$. Thus, the non-stellarator-symmetric extension still minimizes the asymmetric components of the target distribution in $(\alpha,\eta)$ space. It does not require changing the definition of the target field in that space or introducing a new target-field parameterization. Compared with equation \ref{eq:omnigenity residual(stellarator-symmetric)}, equation \ref{eq:omnigenity residual} adds residuals for the sine spectrum, but these components are obtained from the same VMEC equilibrium, Boozer transformation, and coordinate mapping, so no additional equilibrium solving is required. 

\subsection{Non-stellarator-symmetric boundary and SIMSOPT optimization setup}
\label{subsec: Non-stellarator-symmetric boundary and SIMSOPT optimization setup}

We perform fixed-boundary optimization using the SIMSOPT framework. At each iteration, VMEC solves an ideal-MHD equilibrium, after which the Boozer transformation is conducted and OOPS computes the target residual. All configurations are zero-beta vacuum fields without plasma currents. The pressure and toroidal-current profiles are both set to zero.

We use $\psi$ (radial), $\theta$ (poloidal), and $\zeta$ (toroidal) for the flux coordinates and $(R,\phi,Z)$ for the cylindrical coordinates. Stellarator symmetry with the symmetry plane at $\phi=0$ can then be written as
\begin{equation}
\left\{
\begin{array}{rcl}
R(\psi,-\theta,-\zeta) & = & R(\psi,\theta,\zeta), \\
\phi(\psi,-\theta,-\zeta) & = & -\phi(\psi,\theta,\zeta), \\
Z(\psi,-\theta,-\zeta) & = & -Z(\psi,\theta,\zeta).
\end{array}
\right.
\end{equation}
Consequently, $R$ is an even function of $(\theta,\zeta)\rightarrow(-\theta,-\zeta)$, whereas $Z$ is odd. With the VMEC angular convention, the plasma boundary is written as
\begin{equation}
\begin{array}{rcl}
R(\theta,\zeta) & = & \displaystyle\sum_{m,n}
\left[R_{mn}^{\mathrm{c}}\cos(m\theta-nN_{\mathrm{fp}}\zeta)
+R_{mn}^{\mathrm{s}}\sin(m\theta-nN_{\mathrm{fp}}\zeta)\right], \\
Z(\theta,\zeta) & = & \displaystyle\sum_{m,n}
\left[Z_{mn}^{\mathrm{c}}\cos(m\theta-nN_{\mathrm{fp}}\zeta)
+Z_{mn}^{\mathrm{s}}\sin(m\theta-nN_{\mathrm{fp}}\zeta)\right].
\end{array}
\label{eq:vmec boundary}
\end{equation}
The parity relations above imply that a stellarator-symmetric boundary retains only $R_{mn}^{\mathrm{c}}$ and $Z_{mn}^{\mathrm{s}}$, while $R_{mn}^{\mathrm{s}}$ and $Z_{mn}^{\mathrm{c}}$ vanish. For non-stellarator-symmetric optimization, we enable the VMEC asymmetric-boundary option and release both $R_{mn}^{\mathrm{s}}$ and $Z_{mn}^{\mathrm{c}}$ within the truncation range. (We identified and corrected an omission in SIMSOPT's VMEC interface that prevented asymmetric boundary Fourier coefficients from being passed to optimization, as detailed in \ref{app:boundary_transfer}.) Non-stellarator-symmetric optimization therefore expands the boundary design space. OOPS retains the same mapping and target construction, but equation \ref{eq:omnigenity residual} contains more residual components than equation \ref{eq:omnigenity residual(stellarator-symmetric)}. The mapping parameters $A$ and $C$ are prescribed and kept fixed in the present calculations.

The optimization variables are the plasma-boundary coefficients. 
The objective consists of three parts: aspect ratio, edge rotational transform, and the omnigenity residual,
\begin{equation}
f={w}_{A}(A-{A}_{\mathrm{target}}{)}^{2}+{w}_{\iota }(\iota -{\iota }_{\mathrm{target}}{)}^{2}+{w}_{\mathrm{omni}}{f}_{\mathrm{omni}} \ .
\label{eq:objective residual}
\end{equation}
Here, all the weights are set to 1. The numbers of field periods $N_{\mathrm{fp}}$ for QA, QH, and QI are 2, 3, and 3, respectively. The target aspect ratios are 6, 8, and 6.5, and the target edge rotational transforms are 0.52, 0.99, and 0.76, respectively. Aspect ratio and edge rotational transform are imposed with finite weights rather than as exact constraints.

The optimization uses a trust-region reflective nonlinear least-squares algorithm, with continuation through progressively higher boundary, VMEC, and Boozer-spectrum resolutions. The boundary truncation starts from $(m_{\mathrm{max}},n_{\mathrm{max}})=(1,1)$ and is increased sequentially to $(5,5)$. The number of radial grid points NS is $49$, the VMEC resolutions $(\mathrm{MPOL},\mathrm{NTOR})$ at the different stages are $3,4,5,7,8$, and the Boozer-spectrum resolutions $(M_{\mathrm{boz}},N_{\mathrm{boz}})$ are $16,24,32,40,48$. The result of the preceding stage is used as the initial condition for the next stage. The normalized VMEC force residuals of the final six equilibria are all below $10^{-12}$.

The stellarator-symmetric reference configurations and the non-stellarator-symmetric configurations use the same numbers of field periods, target aspect ratios, target edge rotational transforms, optimization algorithm, and resolution-increasing procedure. The former disables the asymmetric-boundary option and uses $C=0$, whereas the latter enables it and uses $C=0.2$.

\subsection{Geometric asymmetry metric}
\label{subsec: Geometric asymmetry metric}
Allowing $R_{mn}^{\mathrm{s}}$ and $Z_{mn}^{\mathrm{c}}$ to vary during optimization does not imply that the final boundary breaks stellarator symmetry. A stellarator-symmetric configuration can appear to have nonzero asymmetric boundary coefficients after a global translation, a tilt about a transverse axis, or a rotation about the toroidal axis in the original coordinate system. The configurations studied here have a prescribed multiple-field-period structure. Within this class of boundaries, global translation and tilt would break the prescribed periodic axis and are therefore excluded by the periodicity and position constraints; the remaining coordinate freedom that must be removed is global toroidal rotation. In addition, the same physical boundary can have different boundary coefficients after reparameterization of the VMEC poloidal angle. Geometric asymmetry should therefore be evaluated in real space after removing the effects of toroidal rotation and poloidal-angle parameterization, rather than inferred directly from whether asymmetric coefficients are nonzero. This evaluation is applied only in post-processing and is not included in the objective in equation \ref{eq:objective residual}.

The ratio of asymmetric boundary-coefficient amplitudes can be used as an auxiliary diagnostic, for example,
\begin{equation}
\gamma =\sqrt{\frac{\sum ({R_{mn}^{\mathrm{s}}}^{2}+{Z_{mn}^{\mathrm{c}}}^{2})}{\sum ({R_{mn}^{\mathrm{c}}}^{2}+{Z_{mn}^{\mathrm{s}}}^{2}+{R_{mn}^{\mathrm{s}}}^{2}+{Z_{mn}^{\mathrm{c}}}^{2})}}.
\end{equation}
However, $\gamma$ changes with the poloidal-angle parameterization, spectral resolution, and coefficient normalization, and does not directly correspond to a real-space distance between boundaries. We therefore do not use it to define geometric asymmetry.

For a boundary whose symmetry-plane direction has not been fixed in advance, stellarator symmetry requires the existence of a toroidal direction $\phi_{\mathrm{s}}$ \cite{imbert2024introduction} such that the boundary remains invariant under
\begin{equation}
(R, \phi, Z) \rightarrow (R, 2\phi_{\mathrm{s}}-\phi, -Z).
\label{eq:stellarator symmetry}
\end{equation}

Therefore, the geometric asymmetry can be defined as the normalized distance between the original boundary and its image under the stellarator-symmetry transformation. For a toroidal cross-section $\phi$, the paired cross-section is
\begin{equation}
{\phi}^{\mathrm{*}}=(2{\phi}_{\mathrm{s}}-\phi)\,\mathrm{mod}\,\frac{2\pi}{{N}_{\mathrm{fp}}}.
\end{equation}

To remove the effect of the VMEC poloidal-angle parameterization, the cross-sectional curve at fixed toroidal angle $\phi_j$ is reparameterized by arc length:
\begin{equation}
{l}_{j}(\theta )=\int_{0}^{\theta }\sqrt{{\left(\frac{\partial R}{\partial {\theta }^{\prime}}\right)}^{2}+{\left(\frac{\partial Z}{\partial {\theta }^{\prime}}\right)}^{2}}\,\mathrm{d}{\theta }^{\prime}.
\end{equation}
\begin{equation}
u=\frac{{l}_{j}}{{L}_{j}},\qquad \qquad 0\leq u<1,\qquad \qquad {L}_{j}={l}_{j}(2\pi ).
\end{equation}
$R$ and $Z$ are then resampled at uniformly spaced normalized arc-length positions. Because the stellarator-symmetry transformation reverses the traversal direction of a cross-sectional curve, while a closed curve has no unique starting point, the paired curve is defined as
\begin{equation}
{u}^{\mathrm{*}}=(-u+{\delta }_{j})\,\mathrm{mod}\,1,
\end{equation}
Here, $\delta_j$ is chosen to minimize the distance between the $j^{\mathrm{th}}$ pair of cross-sections. For a candidate direction $\phi_{\mathrm{s}}$, the local deviation at the $k^{\mathrm{th}}$ sample point on the $j^{\mathrm{th}}$ cross-section is
\begin{equation}
{d}_{jk}^{2}({\phi}_{\mathrm{s}})=[R({u}_{k},{\phi }_{j})-R({u}_{k}^{\mathrm{*}},{\phi }_{j}^{\mathrm{*}}){]}^{2}+[Z({u}_{k},{\phi }_{j})+Z({u}_{k}^{\mathrm{*}},{\phi }_{j}^{\mathrm{*}}){]}^{2}.
\end{equation}
The plus sign in the second term corresponds to $Z\rightarrow-Z$ in equation \ref{eq:stellarator symmetry}. With the optimal shift for each pair, the area-weighted root-mean-square distance for candidate direction $\phi_{\mathrm{s}}$ is
\begin{equation}
D({\phi}_{\mathrm{s}})=\sqrt{\frac{{\sum}_{j,k}{w}_{jk}{d}_{jk}^{2}({\phi}_{\mathrm{s}})}{{\sum}_{j,k}{w}_{jk}}}.
\end{equation}
Here, $w_{jk}$ is the discrete weight associated with the boundary surface element. Area weighting gives cross-sections with different perimeters and surface regions with different local areas their appropriate contributions to the global distance. The effective minor radius corresponding to the mean cross-sectional area is
\begin{equation}
{a}_{\mathrm{ref}}=\sqrt{\frac{\langle A\rangle }{\pi }}.
\end{equation}

The geometric asymmetry metric is finally defined as
\begin{equation}
{\gamma }_{\mathrm{geo}}=\min_{{\phi }_{s}}\frac{D({\phi}_{\mathrm{s}})}{{a}_{\mathrm{ref}}}.
\end{equation}

Minimizing $D(\phi_{\mathrm{s}})$ over $\phi_{\mathrm{s}}$ identifies the angle at which the boundary most closely matches its transformed image. This prevents a rotation of the symmetry plane relative to the numerical coordinate origin from being misidentified as geometric asymmetry. A strictly stellarator-symmetric boundary should satisfy $\gamma_{\mathrm{geo}}=0$ up to discretization error, whereas a nonzero value indicates a real-space deviation that remains after removing toroidal rotation, the cross-sectional starting point, and the poloidal-angle parameterization. We report this dimensionless distance as a percentage.

\section{Optimized configurations without stellarator symmetry}
\label{sec: Results of non-stellarator-symmetric optimization}

\subsection{Boundary geometry and magnetic fields}
\label{subsec: Boundary geometry and target magnetic fields}
Using the method in Section \ref{sec: Optimization method}, starting from a circular cross-section, we obtained non-stellarator-symmetric QA, QH, and QI fixed-boundary ideal-MHD equilibria. The $\gamma_{\mathrm{geo}}$ values are 58.21\%, 36.51\%, and 69.85\%, respectively. These values are obtained after minimizing over the candidate symmetry direction $\phi_s$ and therefore cannot be attributed to global toroidal rotation. The QI configuration deviates most strongly from the stellarator-symmetric subspace, whereas the QH configuration shows the weakest deviation; all three are well outside numerical residuals near the stellarator-symmetric reference boundaries.

\begin{figure}[htbp]
\centering

\begin{minipage}{0.33\textwidth}
    \centering
    \textbf{QA}
\end{minipage}\hfill
\begin{minipage}{0.33\textwidth}
    \centering
    \textbf{QH}
\end{minipage}\hfill
\begin{minipage}{0.33\textwidth}
    \centering
    \textbf{QI}
\end{minipage}

\begin{subfigure}[b]{0.33\textwidth}
    \centering
    \includegraphics[width=\textwidth]{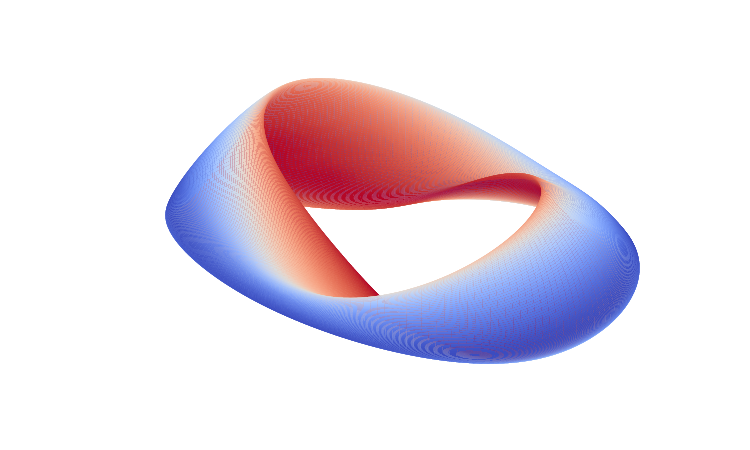}
    \label{fig:QA_b3d}
\end{subfigure}\hfill
\begin{subfigure}[b]{0.33\textwidth}
    \centering
    \includegraphics[width=\textwidth]{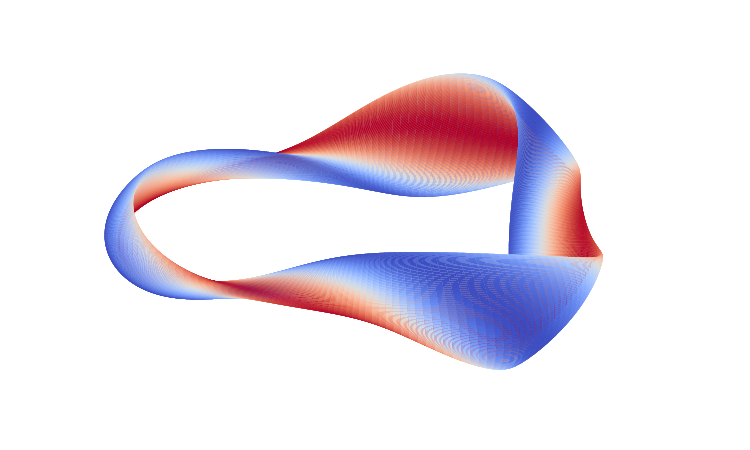}
    \label{fig:QH_b3d}
\end{subfigure}\hfill
\begin{subfigure}[b]{0.33\textwidth}
    \centering
    \includegraphics[width=\textwidth]{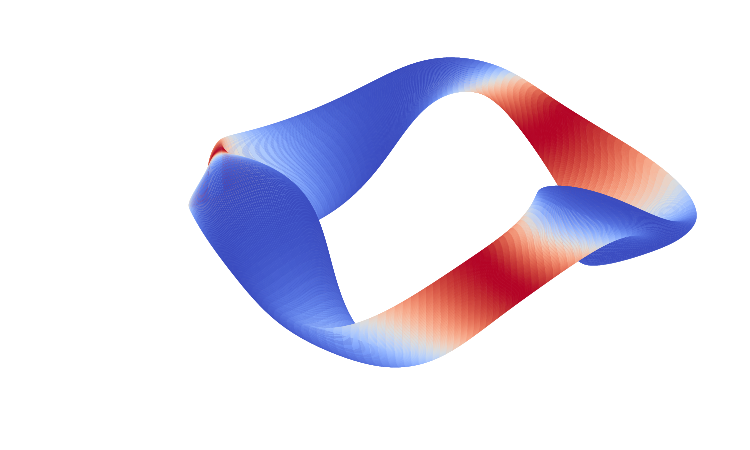}
    \label{fig:QI_b3d}
\end{subfigure}

\vspace{-1.0em}

\begin{subfigure}[b]{0.33\textwidth}
    \centering
    \includegraphics[width=\textwidth]{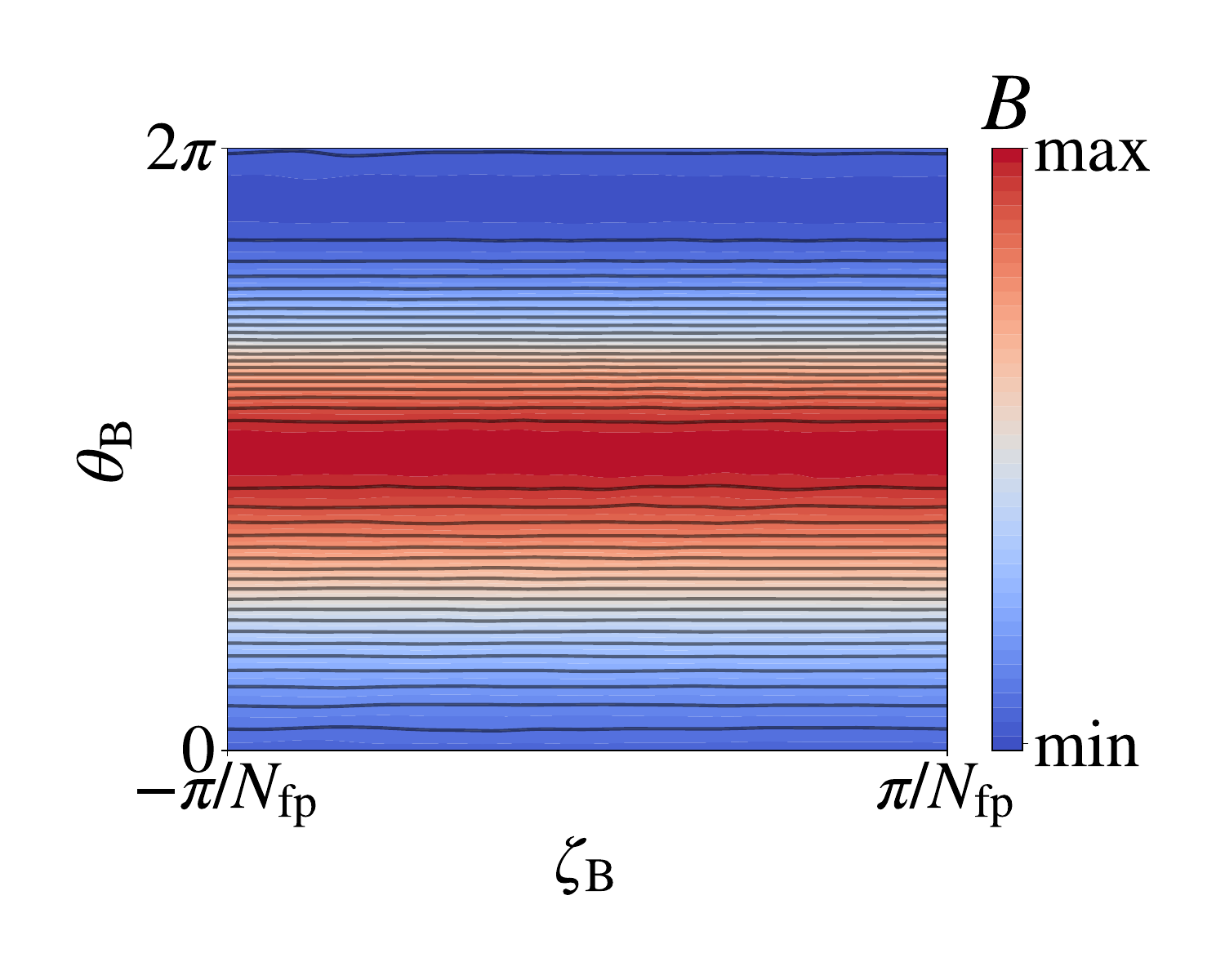}
    \label{fig:QA_b_boozer}
\end{subfigure}\hfill
\begin{subfigure}[b]{0.33\textwidth}
    \centering
    \includegraphics[width=\textwidth]{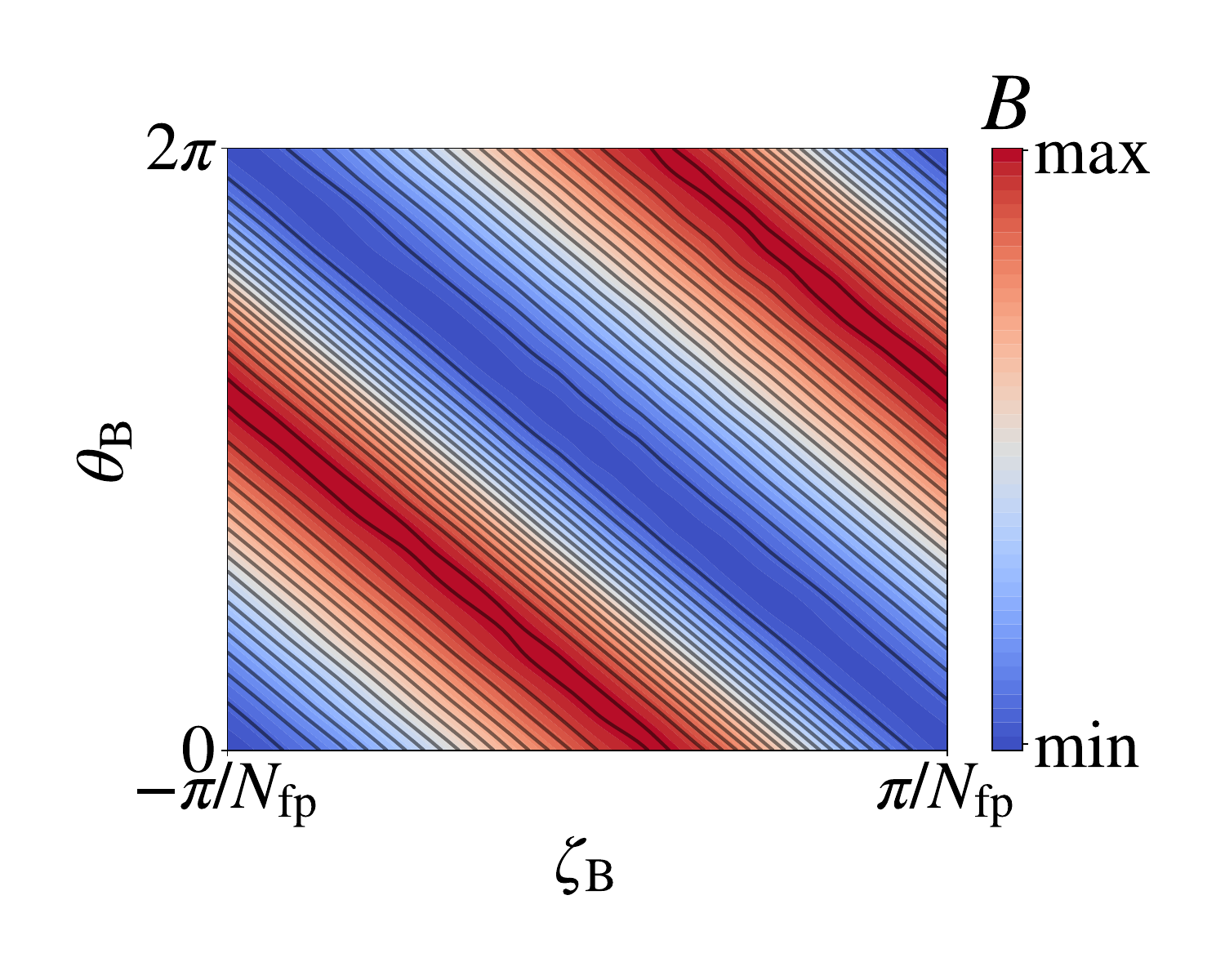}
    \label{fig:QH_b_boozer}
\end{subfigure}\hfill
\begin{subfigure}[b]{0.33\textwidth}
    \centering
    \includegraphics[width=\textwidth]{fig_QI_b_boozer.pdf}
    \label{fig:QI_b_boozer}
\end{subfigure}

\vspace{-1.0em}

\begin{subfigure}[b]{0.33\textwidth}
    \centering
    \includegraphics[width=\textwidth]{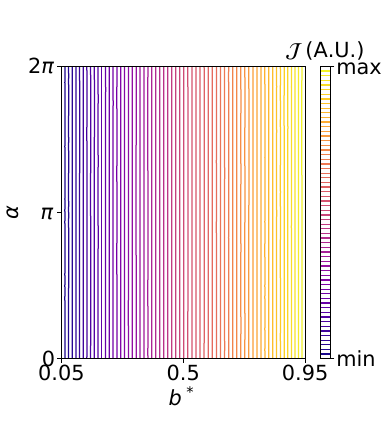}
    \label{fig:QA_J_contours}
\end{subfigure}\hfill
\begin{subfigure}[b]{0.33\textwidth}
    \centering
    \includegraphics[width=\textwidth]{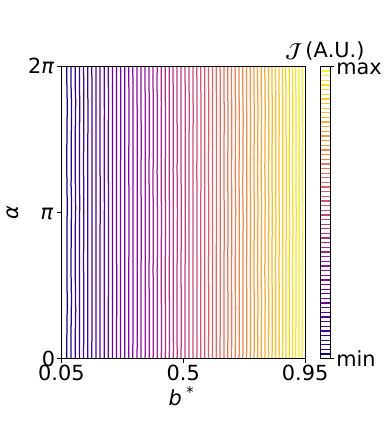}
    \label{fig:QH_J_contours}
\end{subfigure}\hfill
\begin{subfigure}[b]{0.33\textwidth}
    \centering
    \includegraphics[width=\textwidth]{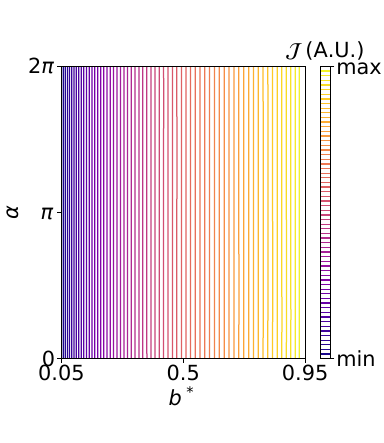}
    \label{fig:QI_J_contours}
\end{subfigure}

\vspace{-1.0em}

\begin{subfigure}[b]{0.31\textwidth}
    \centering
    \includegraphics[width=\textwidth]{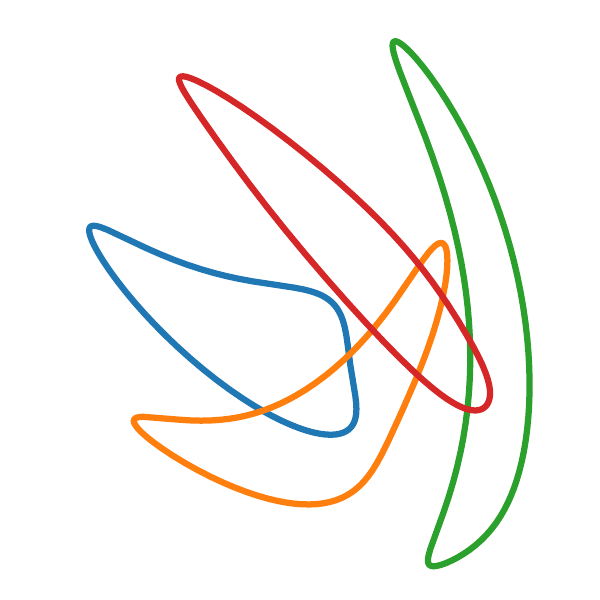}
    \label{fig:QA_cross_sections}
\end{subfigure}\hfill
\begin{subfigure}[b]{0.31\textwidth}
    \centering
    \includegraphics[width=\textwidth]{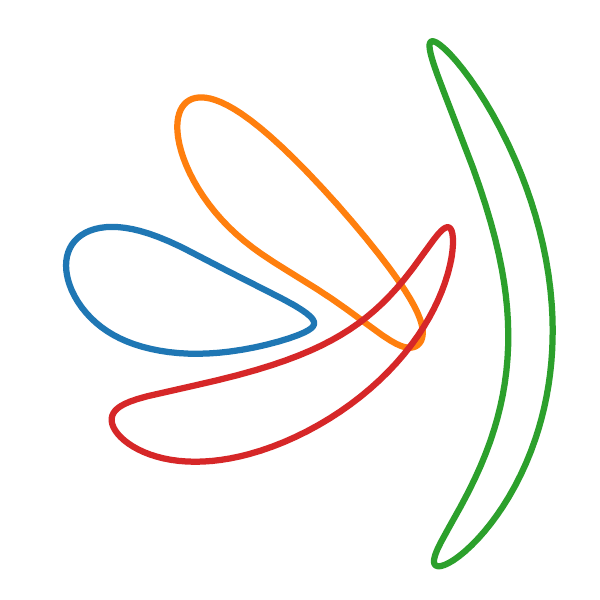}
    \label{fig:QH_cross_sections}
\end{subfigure}\hfill
\begin{subfigure}[b]{0.31\textwidth}
    \centering
    \includegraphics[width=\textwidth]{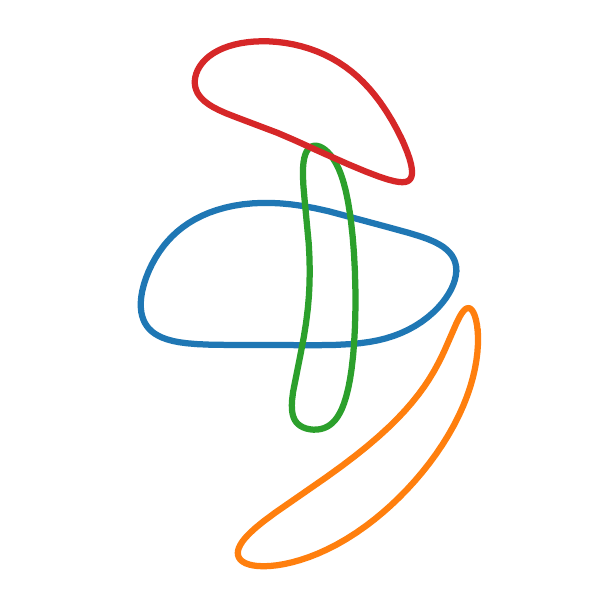}
    \label{fig:QI_cross_sections}
\end{subfigure}

\caption{\textbf{Non-stellarator-symmetric omnigenous configurations.} From top to bottom: 3D plots of the plasma boundary; $B$ contours in Boozer coordinates on the LCFS; the distribution of the normalized second adiabatic invariant $J(\alpha, b^*)$ on the LCFS ($b^*$ is the relative field strength); Toroidal cross-sections of the LCFS at toroidal angles corresponding to 0\%, 25\%, 50\% and 75\% of one field period.}
\label{fig:Boundary geometry and magnetic fields}
\end{figure}

Figure \ref{fig:Boundary geometry and magnetic fields} shows the optimization results of non-stellarator-symmetric omnigenous configurations. The Boozer magnetic-field distributions on the last closed flux surface (LCFS) retain their respective target structures. In all cases, the normalized second adiabatic invariant $J$ varies little with $\alpha$ at fixed $b^*$, consistent with approximate omnigenity. At the same time, the toroidal cross-sections of the LCFS exhibit pronounced geometric asymmetry. These results show that, with the modified mapping and without imposing stellarator symmetry on the boundary, OOPS can retain the corresponding target magnetic-field properties in fixed-boundary equilibria with substantial geometric asymmetry.

\subsection{Effective ripple and fast-particle confinement}
\label{subsec: Effective ripple and fast-particle confinement}

\begin{figure}[htbp]
\centering
\begin{subfigure}[b]{0.48\textwidth}
    \centering
    \includegraphics[width=\textwidth]{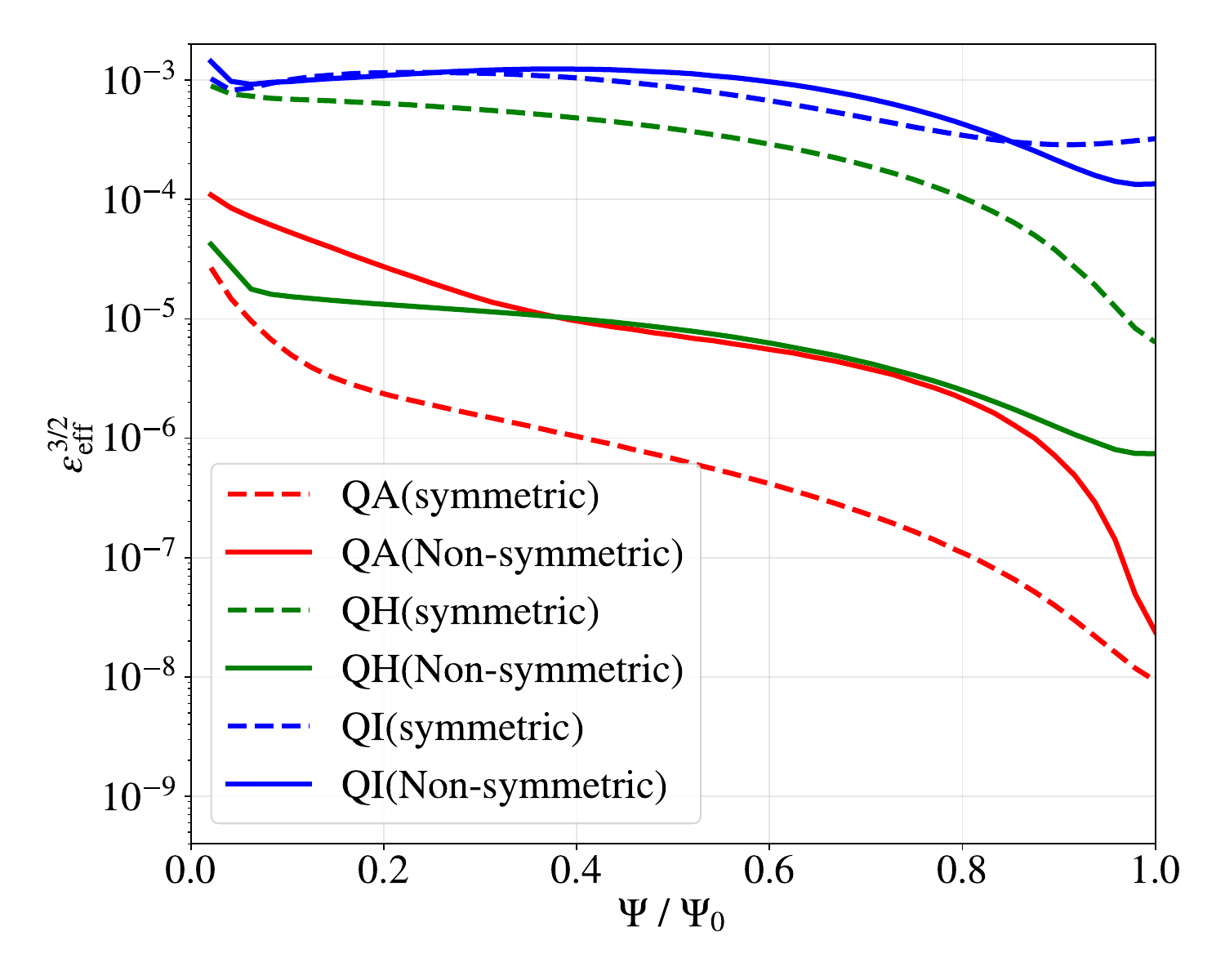}
    \caption{Neoclassical transport coefficient}
    \label{fig:epsilons}
\end{subfigure}
\hfill
\begin{subfigure}[b]{0.48\textwidth}
    \centering
    \includegraphics[width=\textwidth]{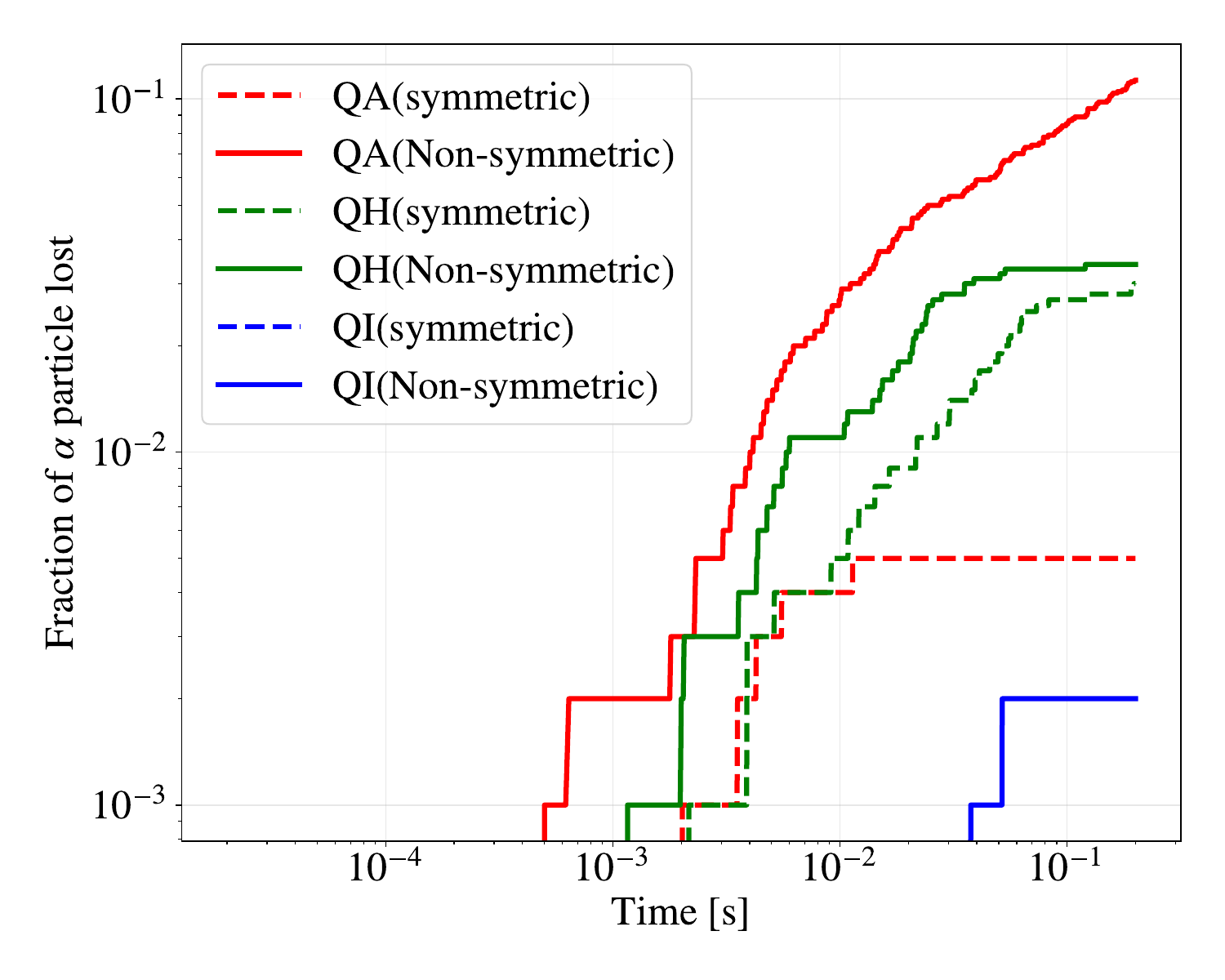}
    \caption{Fast-particle losses at reactor scale}
    \label{fig:loss}
\end{subfigure}
\caption{Confinement properties of all configurations.}
\label{fig:confinement properties}
\end{figure}

Table \ref{tab:summary} summarizes the geometric asymmetry, edge effective ripple, and fast-particle loss fractions for three pairs of configurations, each comprising a stellarator-symmetric reference and its non-stellarator-symmetric counterpart. Figure \ref{fig:confinement properties} shows the effective ripple profiles and fast-particle loss time evolution for all configurations.

\begin{table}[htbp]
\caption{Geometric asymmetry, edge effective ripple, and fast-particle loss fractions of the three pairs of  configurations. The fast-particle loss fractions are obtained from collisionless 3.5-MeV alpha particles launched from the normalized toroidal-flux surface $s =0.25$ and followed until $t=0.2\,\mathrm{s}$.}
\centering
\renewcommand{\arraystretch}{1.5}
\begin{tabular}{lcccc}
\hline
Field type & Boundary constraint & \({\gamma }_{\mathrm{geo}}\) & \({\epsilon }_{\mathrm{eff}}^{3/2}(s=1)\) & Fast-particle loss fraction \\
\hline
QA & Non-stellarator-symmetric & 58.21\% & \(2.39\times {10}^{-8}\) & 11.3\% \\
QA & Stellarator-symmetric & 0 & \(9.26\times {10}^{-9}\) & 0.5\% \\
QH & Non-stellarator-symmetric & 36.51\% & \(7.41\times {10}^{-7}\) & 3.4\% \\
QH & Stellarator-symmetric & 0 & \(6.36\times {10}^{-6}\) & 3.0\% \\
QI & Non-stellarator-symmetric & 69.85\% & \(1.35\times {10}^{-4}\) & 0.2\% \\
QI & Stellarator-symmetric & 0 & \(3.22\times {10}^{-4}\) & 0\% \\
\hline
\end{tabular}
\label{tab:summary}
\end{table}

The effective ripple $\epsilon_{\mathrm{eff}}^{3/2}$ characterizes the neoclassical transport geometry in the $1/\nu$ regime and is computed here using the NEO code \cite{nemov1999evaluation}. For QA, the non-stellarator-symmetric configuration has a higher effective ripple than the symmetric configuration, whereas the opposite tendency is found for QH and QI.

We used the SIMPLE code \cite{albert2020symplectic} to follow collisionless guiding-center orbits. The minor radius of each configuration is scaled to 1.7 m and the mean $B$ to 5.7 T. All particles have an initial energy of 3.5 MeV and are launched from the surface with normalized toroidal flux $s=0.25$. We follow 1000 particles in each configuration until 0.2 s, and use the same settings for all configurations. The loss fractions for the non-stellarator-symmetric QA, QH, and QI configurations are 11.3\%, 3.4\%, and 0.2\%, respectively, compared with 0.5\%, 3.0\%, and 0\% for the corresponding stellarator-symmetric references. Particle confinement is substantially worse for the non-stellarator-symmetric QA configuration, whereas the QH and QI cases remain at nearly the same level as their references. The change in edge effective ripple is also not consistent with the fast-particle losses; the two diagnostics describe different particle-dynamical problems and are not interchangeable \cite{paul2022energetic}. Thus, the three examples demonstrate that non-stellarator-symmetric QA, QH and QI equilibria can be obtained, but do not show a consistent confinement advantage over the stellarator-symmetric reference configurations.

\section{Tendency toward stellarator symmetry in direct QA optimization}
\label{sec: Geometric symmetry tendency in direct QA optimization}

The non-stellarator-symmetric QA configuration in Section \ref{sec: Results of non-stellarator-symmetric optimization} was obtained by fixing $C=0.2$ and thereby selecting a non-stellarator-symmetric mapping in advance. The optimization target was consequently localized in a particular non-stellarator-symmetric region, which may explain the poorer particle confinement of the resulting configuration. Here we remove this mapping constraint, do not use OOPS, and instead directly apply the established QS-optimization method in SIMSOPT to minimize both the cosine and sine non-QA components of the magnetic-field spectrum in Boozer space, while allowing the stellarator-symmetric and asymmetric boundary components to vary together (see \ref{app:boozer_qs}). The objective contains no constraint on $\gamma_{\mathrm{geo}}$ or any other term that would maintain geometric asymmetry.

Starting from a boundary with a circular cross-section, the optimization targets are the same as in Section \ref{sec: Results of non-stellarator-symmetric optimization}: the number of field periods $N_{\mathrm{fp}}=2$, aspect ratio $A_p=6$, and edge rotational transform $\iota=0.52$. The optimized boundary satisfies $\gamma_{\mathrm{geo}}=1.02\%$, has edge $\epsilon_{\mathrm{eff}}^{3/2}=7.99 \times 10^{-10}$, and gives a fast-particle loss fraction of 0.3\% at 0.2 s, indicating that its geometry remains nearly stellarator symmetric. To test whether this result is determined by the symmetric initial condition, we applied the same procedure to three random asymmetric initial conditions for which VMEC converges. 	The initial values of $\gamma_{\mathrm{geo}}$ were 20\%, 30\%, and 50\%, and their final values decrease to 0.4031\%, 0.5888\%, and 0.6584\%, respectively.

\begin{figure}[htbp]
    \centering
    \includegraphics[width=0.8\textwidth]{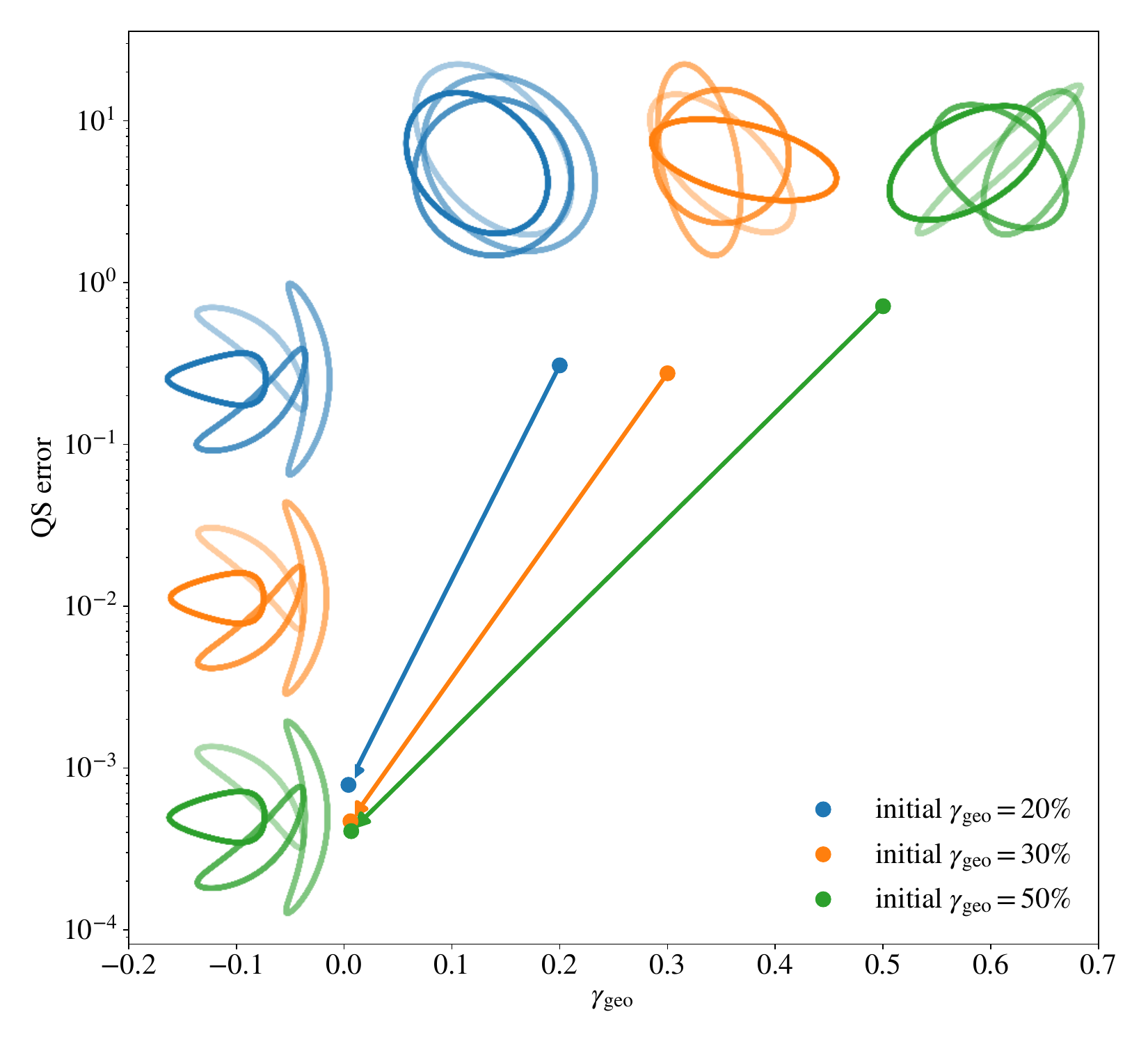}
    \caption{Tendency toward stellarator symmetry in direct QA optimization. QS errors are evaluated using the SIMSOPT diagnostic, which we extended to include non-stellarator-symmetric equilibria. (see \ref{app:ratio_qs})}
    \label{fig:tendency}
\end{figure}

As shown in Figure \ref{fig:tendency}, all initial conditions ultimately enter the low-$\gamma_{\mathrm{geo}}$ region. This indicates that, under the direct QA objective, macroscopic constraints, and local optimization procedure used here, releasing asymmetric boundary components does not cause the optimizer to retain pronounced geometric asymmetry; instead, the results tend toward the stellarator-symmetric region. Whether the observed tendency reflects an intrinsic feature of the QA optimization landscape or arises from the local, gradient-based algorithm used here remains an open question.

Nevertheless, this tendency has implications for future non-stellarator-symmetric optimization. Merely releasing asymmetric boundary degrees of freedom, such as $R_{mn}^{\mathrm{s}}$ and $Z_{mn}^{\mathrm{c}}$, may not be sufficient for an optimizer to explore and retain strongly asymmetric structures. Assessing whether the asymmetric design space contains QA configurations with improved performance may require additional physical objectives that expose the potential value of asymmetry, continuation along asymmetric branches, or broader global-search strategies.

\section{Conclusion and discussion}
\label{sec: Conclusion and discussion}

We extended the OOPS method to optimize non-stellarator-symmetric omnigenous equilibria. The extension exploits the homeomorphic correspondence between asymmetric magnetic fields in Boozer space and symmetric target fields in $(\alpha,\eta)$ coordinates. This property allows the target formulation of OOPS to remain intact, while the residual includes both cosine and sine coefficients of the Boozer spectrum. The formulation introduces no new mapping parameters and requires no extra equilibrium solves, although the sine terms enlarge the residual vector and boundary parameter space. Using VMEC and SIMSOPT, we generated fixed-boundary QA, QH, and QI equilibria that match their target field distributions while exhibiting strong geometric asymmetry. To quantify geometric asymmetry independently of toroidal rotation and coordinate parameterizations, we defined a metric $\gamma_{\mathrm{geo}}$. The optimized configurations reach $\gamma_{\mathrm{geo}}$ values of 58.21\%, 36.51\%, and 69.85\%, respectively. However, their neoclassical transport and fast-particle confinement show no systematic advantage over symmetric benchmarks.
In a separate set of direct QA optimizations, all four runs yielded nearly stellarator-symmetric boundaries.

Modern stellarator designs must balance neoclassical transport, fast-ion retention, MHD stability, and coil complexity \cite{goodman2025quasi, lion2025stellaris, anderson2025comprehensive, swanson2025scoping}. In this study, we explored only an elementary mapping with a constant offset $C$. The broader class of asymmetric mappings permitted by equation \ref{eq:general relation} remains unexamined. Future work should investigate whether these additional geometric degrees of freedom help ease multi-objective trade-offs to establish whether non-stellarator-symmetric configurations offer practical utility for fusion reactors.

\ack{This work was supported by the National Magnetic Confinement Fusion Energy Program of China with Grant No. 2025YFE03060003, the Strategic Priority Research Program of the Chinese Academy of Sciences with Grant No. XDB0790302, the National Natural Science Foundation of China (NSFC) with Grant No. 12475229.}

\data{The data will be uploaded to Zenodo after the peer review process.}

\appendix
\renewcommand{\thesection}{Appendix \Alph{section}}

\section{Extension of SIMSOPT to non-stellarator-symmetric optimization}
\label{app:simsopt_extension}
This appendix describes the modifications made to the SIMSOPT-VMEC interface and the two quasisymmetry (QS) residuals used for general non-stellarator-symmetric equilibria. The first modification transfers the complete boundary spectrum to VMEC. The second retains both cosine and sine components of the magnetic-field strength in the Boozer-spectrum residual. The third extends the QS-ratio residual evaluated directly on a VMEC angular grid. The direct quasi-axisymmetry (QA) optimization reported in section \ref{sec: Geometric symmetry tendency in direct QA optimization} uses the Boozer-spectrum residual described in \ref{app:boozer_qs}, rather than the QS-ratio residual in \ref{app:ratio_qs}.

\subsection{Non-stellarator-symmetric boundary transfer to VMEC}
\label{app:boundary_transfer}
SIMSOPT represents a fixed plasma boundary with the \texttt{SurfaceRZFourier} class. The general boundary representation is given by equation \ref{eq:vmec boundary}, with $R_{mn}^{\mathrm{c}}$, $R_{mn}^{\mathrm{s}}$, $Z_{mn}^{\mathrm{c}}$, and $Z_{mn}^{\mathrm{s}}$ corresponding to the VMEC input arrays RBC, RBS, ZBC, and ZBS, respectively. Stellarator symmetry requires $R_{mn}^{\mathrm{s}}=Z_{mn}^{\mathrm{c}}=0$.

The existing SIMSOPT \texttt{SurfaceRZFourier} class can store and optimize $R_{mn}^{\mathrm{s}}$ and $Z_{mn}^{\mathrm{c}}$ when \texttt{stellsym=False}. However, before each VMEC equilibrium calculation, the original interface transferred only $R_{mn}^{\mathrm{c}}$ and $Z_{mn}^{\mathrm{s}}$ to the Fortran arrays. Consequently, even if the asymmetric boundary degrees of freedom were released in SIMSOPT, they were not included in the subsequent VMEC equilibrium calculation.

We therefore modified \texttt{Vmec.set\_indata()} to check the VMEC flag \texttt{LASYM}. When \texttt{LASYM=T}, the original coefficient transfer is supplemented by
\begin{equation}
R_{mn}^{\mathrm{s}} \longrightarrow \mathrm{RBS}(n,m),
\qquad
Z_{mn}^{\mathrm{c}} \longrightarrow \mathrm{ZBC}(n,m).
\end{equation}
These settings allow the stellarator-symmetric and non-stellarator-symmetric boundary coefficients to vary simultaneously during fixed-boundary optimization.

\subsection{Boozer-spectrum quasisymmetry residual for non-stellarator-symmetric optimization}
\label{app:boozer_qs}
For a general equilibrium, the magnetic-field strength in Boozer coordinates is given by equation \ref{eq:Boozer_B}. A stellarator-symmetric representation contains only the cosine spectrum, whereas a general equilibrium contains both ${B}_{mn}^{\mathrm{c}}$ and ${B}_{mn}^{\mathrm{s}}$. BOOZ\_XFORM provides both components, but the existing SIMSOPT \texttt{Quasisymmetry.J()} implementation constructed the QS residual using only the cosine coefficients. Consequently, the non-stellarator-symmetric-field information contained in sine coefficients was omitted from the objective.

We modified \texttt{Quasisymmetry.J()} to read ${B}_{mn}^{\mathrm{s}}$ when the BOOZ\_XFORM result is asymmetric. For the modes identified as non-QS by the existing mode-selection procedure, the corresponding cosine and sine coefficients are included as separate residual components. The original helicity criterion, surface selection, spectral weighting, and normalization are otherwise unchanged.

\subsection{Quasisymmetry-ratio residual without a Boozer transformation}
\label{app:ratio_qs}
SIMSOPT also provides \texttt{QuasisymmetryRatioResidual}, which evaluates a coordinate-independent QS residual directly from VMEC quantities. The original implementation supported only stellarator-symmetric equilibria and terminated when \texttt{LASYM=T}.

We extended this implementation to include the sine Fourier coefficients \texttt{gmns}, \texttt{bmns}, \texttt{bsubumns}, \texttt{bsubvmns}, \texttt{bsupumns}, and \texttt{bsupvmns}. These coefficients are included when reconstructing the Jacobian, magnetic-field strength, and covariant and contravariant magnetic-field components, as well as the angular derivatives of the field strength. The physical definition and normalization of the original QS-ratio residual remain unchanged.

\bibliographystyle{unsrt}
\bibliography{references}

\end{document}